\newcommand{\PaperTitle}{Estimating Incremental Data Center Power Demand from Cryptographic Transitions}
\newcommand{\PaperSubtitle}{}

\newcommand{\PaperDate}{December 4, 2026}
\newcommand{\PaperAbstract}{Artificial intelligence is accelerating cryptographic transitions faster than data centers replace hardware, yet national electricity forecasts omit the power cost of cryptographic changes. Most encrypted traffic today relies on built-in hardware circuits, most notably for the bulk-encryption standard AES, inside CPUs, network cards, firewalls, and switches. Retiring a hardware-accelerated algorithm before equipment refreshes pushes that work onto slower, power-hungry software. To size this risk across both connection handshakes and bulk encryption, we build an open before-and-after fleet power model calibrated with vendor hardware specifications and reproducible benchmarks across thirteen x86 and ARM devices. As of December 2026, post-quantum and web-certificate updates target handshakes and signatures while leaving bulk AES intact. In our illustrative scenarios, they raise facility power use by a median of 0.09\% for server signing, or 0.15\% in a separate case where they disrupt hardware acceleration. At 500 terawatt-hours of U.S. data center electricity use and \$70 per megawatt-hour, those medians translate to roughly 0.05 to 0.09 gigawatts, or \$30 to \$55 million per year. By contrast, we estimate that a future bulk-encryption shock could cause a 1\% to 5\% increase in aggregate U.S. data center electricity demand, equating to roughly 0.6 to 2.9 gigawatts of continuous demand and \$350 million to \$1.75 billion per year.}
\newcommand{\PaperKeywords}{data center power demand, cryptographic transitions, post-quantum cryptography, hardware offload, cryptographic agility, grid load forecasting}
\newcommand{\PaperJEL}{Q41, Q47, L86, O33}

\newcommand{\PaperSeries}{}

\newcommand{\PaperFontProfile}{libertinus}
\newcommand{\PaperLineSpacing}{single}

\newcommand{\PaperBibTitle}{References}

\newcommand{\PaperDataAvail}{Full hardware inventories, command-line benchmark parameters, raw per-device results, pure-Python model code, and replication instructions are provided in the online Technical Supplement at \url{https://github.com/mjbommar/incremental-power-crypto}.}
\newcommand{\PaperBaseSize}{10pt}
\newcommand{\PaperPaperOption}{letterpaper}
\newcommand{\PaperTitleBackground}{}
\newcommand{\PaperAuthorPlain}{Michael J. Bommarito II}

\newif\ifPaperHasSubtitle\PaperHasSubtitlefalse
\newif\ifPaperHasKeywords\PaperHasKeywordstrue
\newif\ifPaperHasJEL\PaperHasJELtrue
\newif\ifPaperHasMSC\PaperHasMSCfalse
\newif\ifPaperHasSeries\PaperHasSeriesfalse
\newif\ifPaperVenueArxiv\PaperVenueArxivtrue
\newif\ifPaperVenueSSRN\PaperVenueSSRNfalse
\newif\ifPaperVenuePreprint\PaperVenuePreprintfalse
\newif\ifPaperEnginePDF\PaperEnginePDFtrue
\newif\ifPaperBibNatbib\PaperBibNatbibtrue
\newif\ifPaperBibBiblatex\PaperBibBiblatexfalse
\newif\ifPaperBibNumeric\PaperBibNumerictrue
\newif\ifPaperTwoColumn\PaperTwoColumnfalse
\newif\ifPaperHasTitleBackground\PaperHasTitleBackgroundfalse
\newif\ifPaperModuleBoxes\PaperModuleBoxestrue
\newif\ifPaperModuleCode\PaperModuleCodefalse
\newif\ifPaperModuleAlgo\PaperModuleAlgofalse
\newif\ifPaperModuleSI\PaperModuleSItrue
\newif\ifPaperSortCites\PaperSortCitestrue
\newif\ifPaperAIUsed\PaperAIUsedtrue
\newcommand{\PaperAuthorBlock}{%
  {\large Michael J. Bommarito II\textsuperscript{1,2,3}\footnote{Corresponding author: \texttt{michael@bommaritollc.com}. Funding and competing interests: none to declare. Portions of this work were prepared with assistance from large language models. The author is solely responsible for all content, including any errors or omissions.}\par}%
  \vspace{0.4em}{\small%
    \textsuperscript{1}Bommarito Consulting\quad \textsuperscript{2}ALEA Institute\quad \textsuperscript{3}Stanford CodeX\par}%
}

\ifPaperTwoColumn
  \documentclass[\PaperBaseSize,\PaperPaperOption,twocolumn]{article}
\else
  \documentclass[\PaperBaseSize,\PaperPaperOption]{article}
\fi

\usepackage{etoolbox}
\usepackage{iftex}

\ifPDFTeX
  \usepackage[T1]{fontenc}
  \usepackage[utf8]{inputenc}
\fi

\usepackage[american]{babel}
\usepackage{csquotes}   

\usepackage[\PaperPaperOption,margin=0.85in]{geometry}
\usepackage{setspace}       
\usepackage{fancyhdr}       
\usepackage[nobottomtitles*]{titlesec} 
\usepackage{titling}        
\usepackage[bottom]{footmisc} 

\usepackage{amsmath,amssymb}
\usepackage{mathtools}
\usepackage{amsthm}

\usepackage{graphicx}
\graphicspath{{figures/}}          
\usepackage{xcolor}                
\usepackage{float}
\usepackage{rotating}              
\usepackage{pdflscape}             
\usepackage[labelfont=bf,font=small,skip=6pt]{caption}
\usepackage{subcaption}

\usepackage{booktabs}              
\usepackage{tabularx}
\usepackage{longtable}             
\usepackage{threeparttable}        
\usepackage{multirow}
\usepackage{makecell}

\usepackage{eso-pic}

\usepackage{enumitem}

\ifPaperModuleSI
  \usepackage{siunitx}
\fi

  \ifPaperBibNumeric
    \ifPaperSortCites
      \usepackage[numbers,sort&compress,square,comma]{natbib}
    \else
      \usepackage[numbers,square,comma]{natbib}
    \fi
    \newcommand{\PaperBibStyleFile}{plainnat}
  \else
    \usepackage[authoryear,round]{natbib}
    \newcommand{\PaperBibStyleFile}{plainnat}
  \fi
  \newcommand{\PrintBibliography}{%
    \phantomsection\addcontentsline{toc}{section}{\PaperBibTitle}%
    \renewcommand{\refname}{\PaperBibTitle}%
    \bibliography{bib/references}}

\ifPaperBibBiblatex
\fi

\ifPDFTeX
  \ifdefstring{\PaperFontProfile}{libertinus}{%
    \usepackage{libertinus}
    \usepackage[varqu,scaled=0.96]{zi4}
  }{}%
  \ifdefstring{\PaperFontProfile}{newtx}{%
    \usepackage{newtxtext}%
    \usepackage{newtxmath}%
    \usepackage[varqu,scaled=0.95]{zi4}%
  }{}%
  \ifdefstring{\PaperFontProfile}{lmodern}{%
    \usepackage{lmodern}%
  }{}%
  \ifdefstring{\PaperFontProfile}{plex}{%
    \PackageError{paper-template}%
      {font_profile 'plex' is OpenType-only}%
      {Set typography.engine to xelatex or lualatex, or pick another profile.}%
  }{}%
\else
  \usepackage{fontspec}
  \usepackage{unicode-math}
  \defaultfontfeatures{Ligatures=TeX}%
  \ifdefstring{\PaperFontProfile}{libertinus}{%
    \setmainfont{Libertinus Serif}%
    \setsansfont{Libertinus Sans}%
    \setmonofont{Libertinus Mono}[Scale=MatchLowercase,%
      AutoFakeSlant=0.18, AutoFakeBold=1.5]%
    \setmathfont{Libertinus Math}%
  }{}%
  \ifdefstring{\PaperFontProfile}{newtx}{%
    \setmainfont{TeX Gyre Termes}%
    \setsansfont{TeX Gyre Heros}[Scale=0.90]%
    \setmonofont{TeX Gyre Cursor}[Scale=MatchLowercase]%
    \setmathfont{TeX Gyre Termes Math}%
  }{}%
  \ifdefstring{\PaperFontProfile}{lmodern}{%
    \setmainfont{Latin Modern Roman}%
    \setsansfont{Latin Modern Sans}%
    \setmonofont{Latin Modern Mono}[Scale=MatchLowercase]%
    \setmathfont{Latin Modern Math}%
  }{}%
  \ifdefstring{\PaperFontProfile}{plex}{%
    \setmainfont{IBM Plex Serif}%
    \setsansfont{IBM Plex Sans}%
    \setmonofont{IBM Plex Mono}[Scale=MatchLowercase]%
    \setmathfont{STIX Two Math}%
  }{}%
\fi

\ifxetex
  \usepackage[protrusion=true,expansion=false,final]{microtype}
\else
  \usepackage[protrusion=true,expansion=true,factor=1100,final]{microtype}
\fi

\definecolor{gray-50}{HTML}{FAFAFA}
\definecolor{gray-100}{HTML}{F5F5F5}
\definecolor{gray-200}{HTML}{E5E5E5}
\definecolor{gray-300}{HTML}{D4D4D4}
\definecolor{gray-400}{HTML}{A3A3A3}
\definecolor{gray-500}{HTML}{737373}
\definecolor{gray-600}{HTML}{525252}
\definecolor{gray-700}{HTML}{404040}
\definecolor{gray-800}{HTML}{262626}
\definecolor{gray-900}{HTML}{171717}
\definecolor{gray-950}{HTML}{0A0A0A}

\definecolor{accent-50}{HTML}{EFF3F8}
\definecolor{accent-100}{HTML}{D6E0EC}
\definecolor{accent-200}{HTML}{ADC1D9}
\definecolor{accent-300}{HTML}{7C9BBF}
\definecolor{accent-400}{HTML}{4E73A0}
\definecolor{accent-500}{HTML}{2F587F}   
\definecolor{accent-600}{HTML}{264964}
\definecolor{accent-700}{HTML}{1E3A5F}
\definecolor{accent-800}{HTML}{162A44}
\definecolor{accent-900}{HTML}{0F1E31}
\definecolor{accent-950}{HTML}{0A1521}

\definecolor{amber-50}{HTML}{FFFBEB}
\definecolor{amber-600}{HTML}{E67C00}   
\definecolor{amber-800}{HTML}{92400E}

\ifdefined\GrayscaleMode
  \colorlet{accent-50}{gray-100}\colorlet{accent-100}{gray-200}
  \colorlet{accent-200}{gray-300}\colorlet{accent-300}{gray-400}
  \colorlet{accent-400}{gray-500}\colorlet{accent-500}{gray-600}
  \colorlet{accent-600}{gray-700}\colorlet{accent-700}{gray-700}
  \colorlet{accent-800}{gray-800}\colorlet{accent-900}{gray-900}
  \colorlet{accent-950}{gray-950}
  \colorlet{amber-50}{gray-100}\colorlet{amber-600}{gray-600}
  \colorlet{amber-800}{gray-800}
\fi

\colorlet{text-primary}{gray-950}
\colorlet{text-muted}{gray-600}     
\colorlet{primary}{gray-950}        
\colorlet{link}{accent-600}         
\colorlet{url}{accent-600}          
\colorlet{cite}{accent-600}         
\colorlet{rule}{gray-300}
\colorlet{rule-strong}{accent-700}
\colorlet{highlight}{amber-600}     
\colorlet{draft-mark}{amber-800}

\colorlet{callout-keyresult-frame}{accent-600}
\colorlet{callout-keyresult-bg}{accent-50}
\colorlet{callout-caution-frame}{amber-800}
\colorlet{callout-caution-bg}{amber-50}
\colorlet{callout-note-frame}{gray-400}
\colorlet{callout-note-bg}{gray-50}
\colorlet{callout-data-frame}{accent-400}
\colorlet{callout-data-bg}{gray-50}

\colorlet{code-bg}{gray-50}
\colorlet{code-frame}{gray-300}
\colorlet{code-keyword}{accent-700}
\colorlet{code-string}{accent-900}
\colorlet{code-comment}{gray-500}

\colorlet{pt-title}{text-primary}
\colorlet{pt-subtitle}{primary}
\colorlet{pt-section}{primary}
\colorlet{pt-section-rule}{rule}
\colorlet{pt-running-head}{text-primary}
\colorlet{pt-folio}{text-primary}
\colorlet{pt-caption}{text-muted}
\colorlet{pt-abstract-label}{primary}
\colorlet{pt-apparatus-label}{primary}   
\colorlet{pt-draft}{draft-mark}

\makeatletter

\ifdefstring{\PaperLineSpacing}{double}{\doublespacing}{%
  \ifdefstring{\PaperLineSpacing}{onehalf}{\onehalfspacing}{\singlespacing}}

\newcommand{\pt@isodate}{\the\year-\two@digits\month-\two@digits\day}

\ifdefined\DraftMode
  \usepackage[switch,columnwise]{lineno}
  \newcommand{\pt@draftbanner}{%
    {\normalfont\sffamily\bfseries\footnotesize\color{pt-draft}%
      DRAFT\,\textperiodcentered\,\pt@isodate\,\textperiodcentered\,Comments welcome}}
\else
  \newcommand{\pt@draftbanner}{}
\fi

\titleformat{\section}
  {\normalfont\Large\bfseries\color{pt-section}}
  {\thesection}{0.6em}{}
\titleformat{\subsection}
  {\normalfont\large\bfseries\color{pt-section}}
  {\thesubsection}{0.6em}{}
\titleformat{\subsubsection}
  {\normalfont\normalsize\bfseries\color{pt-section}}
  {\thesubsubsection}{0.6em}{}
\titlespacing*{\section}{0pt}{1.4\baselineskip}{0.6\baselineskip}
\titlespacing*{\subsection}{0pt}{1.1\baselineskip}{0.4\baselineskip}

\ifdefined\DraftMode
\else
\fi
\fancypagestyle{plain}{%
  \fancyhf{}%
  \fancyhead[C]{\pt@draftbanner}%
  \fancyfoot[C]{\color{pt-folio}\thepage}}

\theoremstyle{plain}

\theoremstyle{definition}

\theoremstyle{remark}

\ifPaperBibNatbib
  
\fi

\makeatother

\ifPaperModuleBoxes

\usepackage{tcolorbox}
\tcbuselibrary{skins,breakable}

\tcbset{
  papercallout/.style={
    enhanced jigsaw,
    breakable,
    lines before break=3,
    boxrule=0.4pt,
    leftrule=2.5pt,
    arc=1pt,
    left=8pt, right=8pt, top=6pt, bottom=6pt,
    before skip=0.9\baselineskip,
    after skip=0.9\baselineskip,
    fonttitle=\normalfont\sffamily\bfseries\small,
    toptitle=5pt, bottomtitle=2pt,
    titlerule=0pt,
  },
}

\newtcolorbox{keyresult}[1][]{papercallout,
  title={Key result},
  colframe=callout-keyresult-frame, colback=callout-keyresult-bg,
  coltitle=callout-keyresult-frame, colbacktitle=callout-keyresult-bg, #1}

\newtcolorbox{caution}[1][]{papercallout,
  title={Caution},
  colframe=callout-caution-frame, colback=callout-caution-bg,
  coltitle=callout-caution-frame, colbacktitle=callout-caution-bg, #1}

\newtcolorbox{note}[1][]{papercallout,
  title={Note},
  colframe=callout-note-frame, colback=callout-note-bg,
  coltitle=callout-note-frame, colbacktitle=callout-note-bg, #1}

\newtcolorbox{databox}[1][]{papercallout,
  title={Data},
  colframe=callout-data-frame, colback=callout-data-bg,
  coltitle=callout-data-frame, colbacktitle=callout-data-bg, #1}

\fi
\ifPaperModuleCode

\usepackage{listings}

\makeatletter
\lst@AddToHook{Init}{\catcode`\#=12\relax}
\makeatother

\lstdefinestyle{papercode}{
  basicstyle=\ttfamily\small,
  keywordstyle=\color{code-keyword}\bfseries,
  commentstyle=\color{code-comment}\itshape,
  stringstyle=\color{code-string},
  showstringspaces=false,
  columns=fullflexible,
  keepspaces=true,
  tabsize=4,
  breaklines=true,
  breakatwhitespace=true,
  breakindent=1.5em,
  postbreak=\mbox{{\color{code-comment}\footnotesize$\hookrightarrow$}\space},
  frame=leftline,
  framerule=1.5pt,
  rulecolor=\color{code-frame},
  backgroundcolor=\color{code-bg},
  xleftmargin=12pt,
  framexleftmargin=6pt,
  aboveskip=0.9\baselineskip,
  belowskip=0.9\baselineskip,
  captionpos=b,
  upquote=true,
}

\lstnewenvironment{codelisting}[1][]
  {\lstset{style=papercode, #1}}
  {}

\fi

\usepackage{xspace}   

\IfFileExists{preamble/numbers.tex}{%
\newcommand{\nServers}{20{,}000\xspace}
\newcommand{\baseServerW}{400\xspace}
\newcommand{\baseServerMW}{8\xspace}
\newcommand{\baseNonServerMW}{2\xspace}
\newcommand{\baseItMW}{10\xspace}
\newcommand{\basePUE}{1.30\xspace}
\newcommand{\baseFacMW}{13\xspace}

\newcommand{\baseAggTrafficTbps}{60\xspace}

\newcommand{\scOnePct}{0.06\%\xspace}

\newcommand{\scTwoPct}{0.10\%\xspace}

\newcommand{\scThreePct}{0.27\%\xspace}

\newcommand{\scFourPct}{4.1\%\xspace}

\newcommand{\mcDraws}{10{,}000\xspace}

\newcommand{\mcOneMed}{0.09\%\xspace}
\newcommand{\mcOneRange}{0.04--0.19\%\xspace}
\newcommand{\mcTwoMed}{0.15\%\xspace}
\newcommand{\mcTwoRange}{0.08--0.26\%\xspace}
\newcommand{\mcThreeMed}{0.36\%\xspace}
\newcommand{\mcThreeRange}{0.21--0.59\%\xspace}
\newcommand{\mcFourMed}{4.2\%\xspace}
\newcommand{\mcFourRange}{2.3--7.4\%\xspace}

\newcommand{\mcThreeSpearmanTput}{-0.46\xspace}
\newcommand{\mcThreeSpearmanTraf}{+0.53\xspace}

\newcommand{\tdHalfTwenty}{9.5\%\xspace}
\newcommand{\capLossTen}{11.1\%\xspace}
\newcommand{\capJointTenTen}{22.2\%\xspace}

\newcommand{\usHalfPctTWh}{2.5\xspace}
\newcommand{\usHalfPctGW}{0.29\xspace}
\newcommand{\usOnePctTWh}{5.0\xspace}
\newcommand{\usOnePctGW}{0.57\xspace}
\newcommand{\usOnePctCostM}{350\xspace}
\newcommand{\usTwoPctTWh}{10.0\xspace}
\newcommand{\usTwoPctGW}{1.14\xspace}
\newcommand{\usFivePctTWh}{25.0\xspace}
\newcommand{\usFivePctGW}{2.85\xspace}

\newcommand{\usFivePctCostB}{1.75\xspace}
\newcommand{\usTenPctTWh}{50.0\xspace}
\newcommand{\usTenPctGW}{5.71\xspace}

\newcommand{\usLbnlThirtyFivePctGW}{3.70\xspace}

\newcommand{\fleetNodes}{10\xspace}
\newcommand{\fleetAesHwRange}{3.1--12.7\xspace}
\newcommand{\fleetAesHwGbpsRange}{24.8--101.7\xspace}
\newcommand{\fleetAesSwGbpsRange}{1.72--3.05\xspace}
\newcommand{\fleetChachaRange}{1.4--2.6\ensuremath{\times}\xspace}
\newcommand{\fleetAesSwRange}{14--34\ensuremath{\times}\xspace}
\newcommand{\fleetPthreeEightFourRange}{8.4--12.4\ensuremath{\times}\xspace}
\newcommand{\fleetMldsaRange}{38--63\ensuremath{\times}\xspace}
\newcommand{\fleetRsaThreeKRange}{37--84\ensuremath{\times}\xspace}

\newcommand{\webNodes}{3\xspace}
\newcommand{\webAesHwRange}{0.39--1.01\xspace}
\newcommand{\webPthreeEightFourRange}{1.9--6.7\ensuremath{\times}\xspace}
\newcommand{\webRsaThreeKRange}{13--29\ensuremath{\times}\xspace}
}{}

\newcommand{\term}[1]{\emph{#1}}               
\newcommand{\keyterm}[1]{\textbf{\color{primary}#1}}  

\newcommand{\code}[1]{\texttt{#1}}

\ifPaperModuleAlgo
  \usepackage{algorithm}
  \usepackage{algpseudocodex}   
\fi

\AtBeginEnvironment{quotation}{\small}

\usepackage{xurl}       
\usepackage{hyperref}
\usepackage{orcidlink}  

\hypersetup{
  colorlinks=true,
  linkcolor=link,
  citecolor=cite,
  urlcolor=url,
  pdfcreator={paper-template (LaTeX)},
  bookmarksnumbered=true,
  bookmarksopen=true,
}
\ifdefined\AnonMode
  \hypersetup{pdftitle={\PaperTitle}, pdfauthor={}, pdfsubject={}, pdfkeywords={}}
\else
  \hypersetup{
    pdftitle={\PaperTitle},
    pdfauthor={\PaperAuthorPlain},
    pdfsubject={\PaperAbstract},
    pdfkeywords={\PaperKeywords\ifPaperHasJEL; JEL: \PaperJEL\fi},
  }
\fi

\usepackage[capitalize,nameinlink]{cleveref}
\crefname{table}{Table}{Tables}
\crefname{figure}{Figure}{Figures}
\crefname{equation}{Eq.}{Eqs.}
\crefname{algorithm}{Algorithm}{Algorithms}

\begin{document}


\thispagestyle{plain}%

\ifPaperHasTitleBackground
  \AddToShipoutPictureBG*{%
    \AtPageUpperLeft{%
      \raisebox{-\height}{\includegraphics[width=\paperwidth]{\PaperTitleBackground}}}}
\fi

\begin{center}
  {\LARGE\bfseries\color{pt-title}\PaperTitle\par}
  \ifPaperHasSubtitle
    \vspace{0.5em}
    {\large\color{pt-subtitle}\PaperSubtitle\par}
  \fi
  \vspace{1.2em}

  \ifdefined\AnonMode
    {\large Anonymous Author(s)\par}
    \vspace{0.3em}{\small\color{text-muted}Submission under double-blind review\par}
  \else
    {\renewcommand{\thefootnote}{\fnsymbol{footnote}}\PaperAuthorBlock}%
    \setcounter{footnote}{0}%
  \fi

  \ifPaperHasSeries
    \vspace{0.6em}{\small\color{text-muted}\PaperSeries\par}
  \fi

  \vspace{0.8em}
  {\PaperDate\par}
  \ifPaperVenueSSRN
    \vspace{0.2em}{\small\color{pt-draft}Working paper — draft; comments welcome\par}
  \fi
\end{center}

\vspace{0.6em}

\begin{abstract}
\noindent\PaperAbstract
\end{abstract}

\vspace{1.0em}

\section{Introduction}
\label{sec:intro}

National forecasts of U.S. data center electricity demand focus primarily on surging artificial intelligence compute loads \citep{shehabi2024lbnl,smith2026lbnl}.
They do not, however, treat cryptographic upgrades as a distinct driver of power demand.
Yet the same AI advances pulling gigawatts onto the grid are also accelerating codebreaking, adding urgency to quantum readiness and ``harvest now, decrypt later'' risk.\footnote{That is, recording encrypted traffic today to decrypt once the tools exist.}
As a result, deadlines for retiring old cryptography are compressing well below five-to-ten-year hardware refresh cycles.
Under illustrative cloud assumptions, today's web-certificate and post-quantum updates add a median 0.09\% facility power premium, or 0.15\% in a separate case where the updates disrupt hardware acceleration.
At a 500\,TWh/yr U.S. baseline and \$70/MWh, those medians translate to roughly 0.05--0.09\,GW and \$30--\$55\,M/yr.
By contrast, we estimate that a future bulk-encryption shock could cause a 1--5\% increase in aggregate U.S. data center electricity demand, equating to roughly 0.6--2.9\,GW of continuous demand and \$350\,M--\$1.75\,B/yr.

Understanding why two cryptographic transitions can have vastly different grid impacts starts with how encrypted connections work.
Every secure connection performs two separate jobs.
The \term{handshake} checks digital certificates and agrees on a secret key once when a session begins, much like checking a passport at a border.
\term{Bulk encryption} then continuously scrambles every gigabyte of data moving over networks or sitting on disk.
For more than twenty years, bulk encryption has relied on one global standard, the Advanced Encryption Standard (AES).
That stability let chipmakers etch tiny, ultra-efficient AES circuits directly into server CPUs, network cards, firewalls, switches, and storage drives.
Those built-in circuits make encryption almost free in electricity, but fixed-function network chips cannot be reprogrammed for a new formula.
If a security break, mode retirement, or policy mandate ever forced data centers off built-in AES circuits, scrambling that same traffic in general-purpose software could require 2$\times$ to 30$\times$ more processor work.
We call the resulting extra electricity the \keyterm{cryptographic transition power premium}.

\begin{figure}[t]
  \centering
  \includegraphics[width=0.95\linewidth,
    alt={Horizontal timeline from August 2024 NIST PQC standards through December 2026 advisories to Chrome's March 15, 2027 100-day CA cutoff, contrasted against a 5-to-10-year hardware refresh cycle.}]{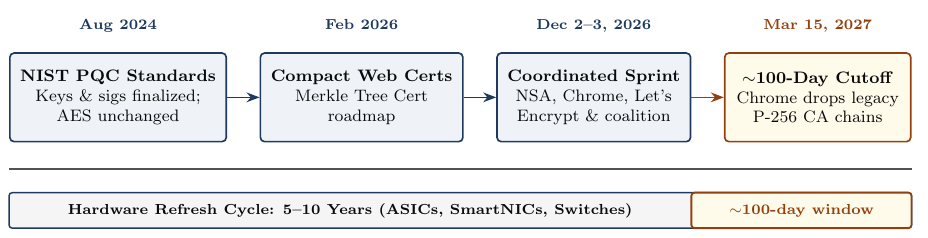}
  \caption{Compressed cryptographic transition velocity versus data center hardware lifecycles, 2024--2027. All 2024--2027 directives concern asymmetric cryptography and authentication (including key establishment, web certificates, and firmware trust) while leaving AES bulk encryption intact, yet Chrome's $\sim$100-day cutoff shows industry-wide deprecation can be mandated far faster than 5--10 year silicon refresh cycles \citep{nist2024fips203,nist2024fips204,chrome2026mtc,nsa2026advisory,chrome2026p256,letsencrypt2026crypto}.}
  \label{fig:timeline}
\end{figure}

On December~2--3, 2026, this timeline mismatch became an immediate operational sprint (\cref{fig:timeline}).
After years of preparation around new post-quantum standards and compact web certificates,\footnote{NIST finalized ML-KEM (FIPS~203) and ML-DSA (FIPS~204) in August 2024 \citep{nist2024fips203,nist2024fips204}, and Google Chrome introduced its Merkle Tree Certificate (MTC) roadmap in February 2026 to avoid oversized post-quantum certificate chains \citep{chrome2026mtc}. Both the UK NCSC \citep{ncsc2026statement} and NIST \citep{nist2026statement} reaffirmed confidence in these standards in December 2026.}
governments, browsers, and certificate authorities issued synchronized directives.
The U.S. National Security Agency urged immediate post-quantum migration \citep{nsa2026advisory}, alongside a nine-company industry coalition \citep{industry2026joint}.
Google Chrome gave operators roughly 100 days, until \textbf{March~15, 2027}, to retire legacy certificate-authority keys, and Let's Encrypt accelerated its post-quantum certificate rollout.\footnote{The NSA advisory preceded CNSA~2.0's January~1, 2027 milestone for new National Security System acquisitions, while CNSA~2.0 retains AES-256 for bulk encryption \citep{nsa2022cnsa20}. Chrome's March~15, 2027 cutoff targets ECDSA~P-256 (\code{secp256r1}) CA keys while encouraging server-key migration and hybrid \code{X25519MLKEM768} key agreement \citep{chrome2026p256}. Let's Encrypt accelerated ML-DSA MTC work (aiming for early February 2027, without a firm date), noted its own ECDSA roots and intermediates already use P-384, and recommended P-384 (\code{secp384r1}) and RSA-3072 defaults for ACME clients \citep{letsencrypt2026crypto}.}

Crucially, every 2026--2027 directive targets asymmetric (public-key) cryptography and authentication, including connection handshakes, certificate signatures, and firmware trust, while leaving hardware AES intact for bulk data.
Moreover, Chrome's mandatory cutoff applies only to certificate-authority keys, which sign once at issuance, whereas upgrading website server keys is recommended rather than forced.
Moving server keys from P-256 to P-384 is likewise an interim classical hardening step rather than a quantum-resistant upgrade.
Yet a 100-day browser cutoff proves that industry-wide deprecation can be mandated in a single quarter.

Full-round AES-256 remains unbroken and structurally insulated from algebraic public-key and lattice attacks, retaining a 128-bit security margin even against quantum search.
Nevertheless, recent AI-assisted results span asymptotic lattice algorithms, sub-exponential satisfiability proofs, and attacks on reduced-round symmetric ciphers.
Policy shifts, such as retiring a specific AES mode or mandating a national cipher, pose a similar risk.
Together, these pressures show why fixed-function bulk-encryption hardware creates a real tail risk if AES were ever forced into retirement.\footnote{\emph{Asymptotic} results are theoretical and not yet practical; \emph{reduced-round} attacks target simplified variants with fewer rounds than the deployed cipher. In 2026, public AI-assisted mathematics and cryptanalysis releases demonstrated rapid progress across both asymmetric and symmetric domains without breaking deployed full-round standards. Anthropic published Lean~4--formalized asymptotic (``galactic'') quantum algorithms for structured Module-LWE lattices and a sub-exponential deterministic \#3-SAT refutation of the Exponential Time Hypothesis (\url{https://github.com/anthropics/formal-math}). It also released reduced-round symmetric key-recovery artifacts for 7-round AES-128 (versus 10 rounds for full AES-128 and 14 for AES-256), 13-round LEA-128, and the HAWK lattice candidate (\url{https://github.com/anthropics/cryptography-research-demo}). OpenAI published an independent asymptotic ETH refutation and exact quantum-factoring circuit results among 376 mathematical manuscript families (\url{https://github.com/openai/math}). Because fixed-function offload silicon typically hardwires specific AEAD modes such as AES-GCM, even a mode-level deprecation or non-AES sovereign cipher mandate can trigger the same hardware cliff without breaking the AES-256 block cipher itself.}

This letter contributes three reproducible building blocks for operators, architects, and grid planners.
First, we pair commercial offload-cliff evidence with a \fleetNodes-node x86 and \webNodes-device ARM cryptographic benchmark (\cref{sec:cliff}).
Second, we build a net before-and-after facility power model with disclosed scenario-input distributions and an explicit capacity-displacement boundary (\cref{sec:model}).
Third, we derive conditional fleet-weighted U.S. scaling bounds, a wall-power validation protocol, and design takeaways (\cref{sec:scenarios,sec:validation,sec:implications}).

\section{Hardware Offload Cliffs and Benchmarks}
\label{sec:cliff}

To see why a bulk-cipher change matters for electricity demand, it helps to understand what ``hardware AES'' means inside a modern data center.
Because AES has served as the world's workhorse bulk cipher for more than two decades, chipmakers etched specialized AES circuits directly into every modern server CPU \citep{gueron2010aesni}.
Those dedicated circuits encrypt gigabytes per second on a single processor core for a few watts.
If AES were retired, a server CPU could still adopt a replacement cipher through a software update.
One fallback is \term{vectorized software} running a software-friendly backup cipher, which reuses the chip's general-purpose parallel math units and is moderately slower.
The other is \term{unaccelerated software fallback}, running AES without those dedicated circuits, which is over an order of magnitude slower.

Outside the server CPU, hardware specialization goes even further (\cref{tab:hardware_cliffs}).
Much of a data center's bulk encryption runs on fixed-function silicon rather than server CPUs.
Data in flight is encrypted inside firewalls, smart network interface cards (SmartNICs), data processing units (DPUs), and top-of-rack switches; data at rest is encrypted inside self-encrypting storage drives.
This practice is called \term{hardware offload}.
These hardwired circuits move terabits of encrypted data per second at negligible electricity cost, but unlike a CPU they cannot be reprogrammed for a new cipher.
Negotiating an algorithm not supported by that hardware acceleration triggers an \keyterm{algorithm compatibility cliff}, pushing encryption off low-power network chips onto power-hungry host CPUs.

\begin{table}[t]
\centering
\caption{Hardware cryptographic offload and fallback behavior across infrastructure layers. Vendor specifications are in the online Technical Supplement.}
\label{tab:hardware_cliffs}
\footnotesize
\begin{tabular}{@{}>{\raggedright\arraybackslash}p{3.5cm}>{\raggedright\arraybackslash}p{4.6cm}>{\raggedright\arraybackslash}p{5.5cm}@{}}
\toprule
\textbf{Infrastructure layer} & \textbf{Current hardware offload} & \textbf{Effect of bulk cipher change} \\
\midrule
Server CPUs \citep{gueron2010aesni} & Dedicated AES + vector units & Drops to slower vector software \\
Firewalls \citep{fortinet2026offload} & Fixed-function chip offload & Unsupported ciphers fall back to CPU \\
SmartNICs / DPUs \citep{nvidia2026doca} & Inline packet AES offload & Shifts to DPU or host CPU cores \\
Core switches \citep{cisco2025nexus} & Wire-rate link encryption (12.8\,Tbps) & Strands switch silicon; shifts to hosts \\
Cloud stacks \citep{google2026crypto} & Offloaded transport + storage AES & Separate network \& storage remediation \\
\bottomrule
\end{tabular}
\end{table}

Vendor documentation confirms that this cliff already exists in production hardware (\cref{tab:hardware_cliffs}).
Commercial firewalls, SmartNICs, and cloud transport stacks hardwire AES into dedicated offload paths, falling back to software CPU execution for unsupported ciphers \citep{fortinet2026offload,nvidia2026doca,google2026crypto}.
To see the scale of this cliff, consider a single 1RU top-of-rack switch capable of encrypting up to 12.8\,Tbps of unidirectional traffic at wire rate \citep{cisco2025nexus}.
At 20\% average link utilization, about 2.6\,Tbps of that traffic is active.
Moving even a single encryption pass off switch silicon onto host CPUs (at an illustrative 6\,W/core) quickly multiplies the workload: fast hardware AES at 50\,Gbps/core takes roughly 50 cores ($\sim$0.3\,kW), vectorized software at 15\,Gbps/core takes about 170 cores ($\sim$1\,kW), and unaccelerated software at 2\,Gbps/core takes over 1,200 cores (7--8\,kW).\footnote{These core-power figures exclude server chassis, memory bandwidth, and cooling. Replacing both ingress decryption and egress encryption on transit links doubles byte processing while converting link-layer protection into an end-to-end host boundary.}

To calibrate CPU-side transition penalties across hardware generations, we ran a reproducible single-core OpenSSL benchmark across \fleetNodes heterogeneous Linux x86 hosts spanning five Intel and AMD processor generations.
We corroborated it with browser WebCrypto runs across \webNodes ARM mobile clients: two Android smartphones and one Apple Silicon iPad.
Each x86 host measures three bulk-encryption paths: hardware AES, ChaCha20 as the vectorized software backup cipher, and software-fallback AES with dedicated AES circuits turned off while general vector units stay active.
Each also measures handshake key-exchange and signature operations.
\PaperDataAvail{}
These laboratory single-core runs are illustrative calibration points, not universal production constants across multi-socket servers and full network stacks.
\Cref{sec:model} therefore derates the lab speeds to reflect real-world overhead and sweeps wide input ranges.

\begin{figure}[t]
  \centering
  \includegraphics[width=0.92\linewidth,
    alt={Two-panel 10-node x86 fleet benchmark: bulk encryption throughput across five CPU classes and 10-node latency ranges for KEM and signature algorithms.}]{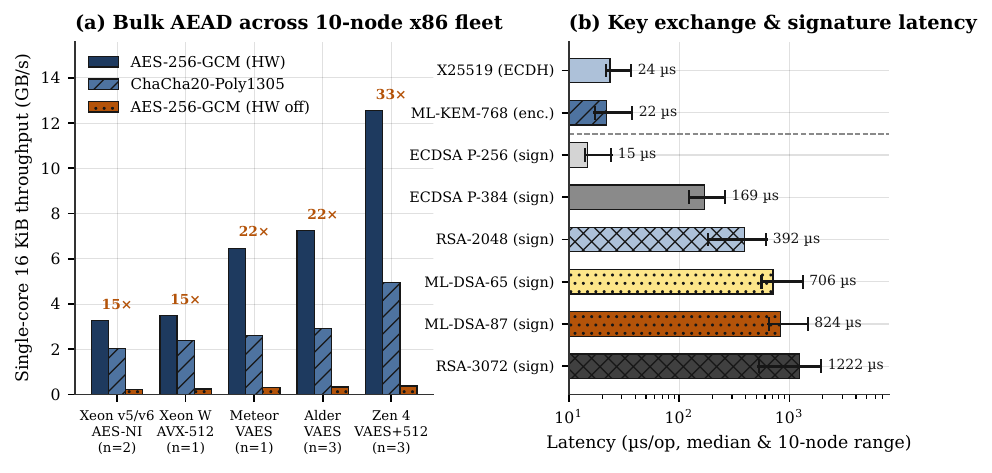}
  \caption{Reproducible OpenSSL single-core cryptographic benchmark across \fleetNodes Linux x86 hosts spanning five processor generations. \textbf{(a)} Bulk 16\,KiB encryption throughput shows newer chips with wider AES circuits derive a larger relative speedup, from 14--16$\times$ on older Xeons to 21--22$\times$ on Meteor/Alder Lake and 33--34$\times$ on Zen~4. \textbf{(b)} Handshake operation latency for key exchange and digital signatures on a log scale; bars show medians and whiskers show the 10-node min--max range.}
  \label{fig:microbenchmark}
\end{figure}

Three calibration findings emerge from \cref{fig:microbenchmark}:

First, \textbf{newer CPUs in our testbed derive a larger relative throughput advantage from dedicated AES circuits.}
Single-core hardware AES spans \fleetAesHwRange~GB/s across our x86 hosts, a roughly fourfold rise across generations that exceeds 100\,Gbps/core on the fastest nodes.
This pushes the relative hardware-to-software AES ratio to \fleetAesSwRange overall.\footnote{By processor generation in our testbed, the hardware-to-software AES ratio rises from 14.3--16.1$\times$ on pre-VAES Xeons (software AES 215--240\,MB/s) to 20.8--22.4$\times$ on Meteor/Alder Lake and 32.9--33.7$\times$ on Zen~4 (software AES 372--382\,MB/s).}
Because software AES throughput also rises on newer cores, a larger relative ratio does not by itself imply more added core-seconds per byte, $\frac{1}{T_1} - \frac{1}{T_0}$.
Turning off hardware AES serves strictly as an \emph{illustrative worst-case stress test} of what happens without dedicated circuits, not as a proposed replacement cipher.

Second, \textbf{vectorized software substitution remains comparatively efficient across every x86 generation tested.}
Switching from hardware AES to ChaCha20 incurs a \fleetChachaRange CPU-time penalty across all \fleetNodes hosts, ranging from 1.45--1.75$\times$ on older Xeons to 2.37--2.57$\times$ on newer Intel and AMD chips.

Third, \textbf{stronger handshake signatures cost much more per signature yet stay small at facility scale.}
Across all \fleetNodes x86 hosts, standalone post-quantum key exchange with ML-KEM-768 has a similar measured CPU cost to classical X25519.
Hybrid \code{X25519MLKEM768} retains both operations, adding only about 4\% of our most likely 0.5\,ms signing increment.
By contrast, migrating off legacy P-256 signatures raises per-signature CPU time by \fleetPthreeEightFourRange to \fleetRsaThreeKRange depending on the target scheme, corroborated by \webPthreeEightFourRange to \webRsaThreeKRange spreads across the \webNodes ARM mobile clients.\footnote{Under OpenSSL on x86, standalone server-side ML-KEM-768 encapsulation (22\,$\mu$s median) is comparable to X25519 (24\,$\mu$s), so hybrid X25519MLKEM768 retains both operations; leaving ECDSA~P-256 raises signing time by \fleetPthreeEightFourRange for ECDSA~P-384, \fleetMldsaRange for ML-DSA-65, and \fleetRsaThreeKRange for RSA-3072 (roughly 3$\times$ slower than RSA-2048, making ML-DSA-65 faster to sign than RSA-3072 on every host). ARM mobile WebCrypto runs (\webAesHwRange~GB/s AES) span \webPthreeEightFourRange for P-384 and \webRsaThreeKRange for RSA-3072 (2.7--2.9$\times$ over RSA-2048); browser wrapper caveats are detailed in the Technical Supplement.}
Endpoint signing executes once per full handshake, and certificate-authority signing only at issuance.
These handshake upgrades therefore remain modest at facility scale unless extreme connection churn or fragmented handshake packets degrade network efficiency \citep{chrome2026mtc,letsencrypt2026crypto}.

\section{Power Model}
\label{sec:model}

\begin{figure}[t]
  \centering
  \includegraphics[width=0.90\linewidth,
    alt={Flow diagram linking compressed timelines to algorithmic cost, hardware offload cliff, software layer migration, direct power, and capacity displacement.}]{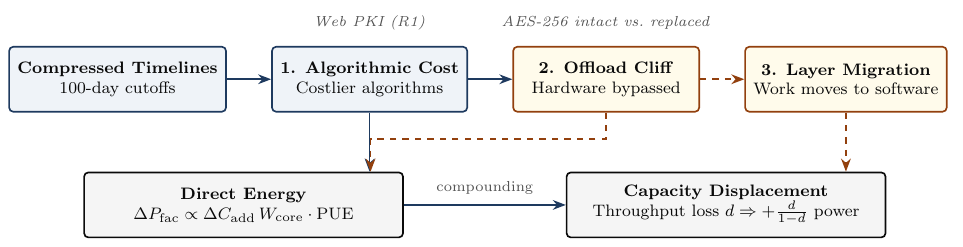}
  \caption{Three compounding transmission channels driving incremental power demand during a cryptographic transition. Conditional endpoint-signing and web-certificate transitions remain confined to stage~1, where the R1 median is \mcOneMed and the P10--P90 range is \mcOneRange; symmetric cipher disruption activates stages~2 and~3, compounding direct CPU power with potential whole-system capacity displacement.}
  \label{fig:shock_channels}
\end{figure}

In the June 2026 update from Lawrence Berkeley National Laboratory (LBNL), networking equipment accounts for 4.5\% of U.S. data center electricity \citep{smith2026lbnl}.
That historical share is a poor guide to an accelerated cryptographic transition, because the core mechanism shifts load \emph{off} fixed-function network silicon and \emph{onto} higher-wattage host CPUs (\cref{fig:shock_channels}).
Conversely, some traffic is \emph{already} encrypted on host CPUs, so counting all of its replacement work as new load would overstate the net penalty.
We therefore formulate a net before-and-after accounting model, paired with a top-down share check and a separate capacity-displacement boundary.

Consider a conventional cloud facility with $N$ physical servers, average bidirectional traffic $B$ (Gbps/server), baseline IT load $P_{\mathrm{IT},0}$ (MW), and Power Usage Effectiveness $\mathrm{PUE}$, the ratio of total facility power to IT power.
Baseline facility demand is then $P_{\mathrm{fac},0} = P_{\mathrm{IT},0}\cdot\mathrm{PUE}$.

To avoid double-counting existing CPU encryption, we split affected traffic into two disjoint shares ($f_{\mathrm{off}} + f_{\mathrm{cpu}} \le 1$).
The first share, $f_{\mathrm{off}}$, is traffic currently accelerated by fixed-function silicon (near-zero baseline host CPU work) that moves to software at effective throughput $T_1$ (Gbps/core) across $L_1$ effective passes.
The second, $f_{\mathrm{cpu}}$, is traffic already encrypted on host CPUs at baseline $(L_0, T_0)$ that shifts to $(L_1, T_1)$, with displaced host AES work subtracted.
Here $L_1$ is the workload-weighted average number of times a byte is encrypted or decrypted as it crosses separate boundaries.
For example, $L_1 = 1.5$ corresponds to half of traffic encrypted once in transit and half encrypted twice (once on the wire and once at rest in object storage).
Because $B$ measures network traffic, the model sizes encryption in flight; encryption at rest enters only through $L_1$, as an extra pass on bytes that also cross the network (\cref{sec:limitations}).
Adding asymmetric handshake overhead at $H$ full handshakes per server-second and incremental CPU time $\Delta t_{\mathrm{hs}}$ (ms/handshake) yields net incremental busy cores
\begin{equation}
\label{eq:cores}
\Delta C_{\mathrm{add}} \;=\; N B \left[ f_{\mathrm{off}}\frac{L_1}{T_1} \;+\; f_{\mathrm{cpu}}\max\!\left(0,\,\frac{L_1}{T_1} - \frac{L_0}{T_0}\right) \right] \;+\; N H \,\frac{\Delta t_{\mathrm{hs}}}{1000}.
\end{equation}
\textbf{In plain terms: traffic that loses its hardware help needs CPU cores for all of its encryption, traffic already on CPUs needs cores only for the added work, and each handshake adds a little time.}
For example, suppose a byte is already encrypted on the host CPU with hardware AES and switches to ChaCha20.
\Cref{eq:cores} then counts only the \emph{difference} in core-seconds per byte, not the full replacement cost.
In general, net IT power change reflects existing-host marginal power, any new chassis provisioned once headroom is exhausted, and power saved by idling bypassed silicon: $\Delta P_{\mathrm{IT}} = \Delta P_{\mathrm{existing}} + n_{\mathrm{new}} P_{\mathrm{new}} - \Delta P_{\mathrm{saved}}$.
In our scenario runs we set $\Delta P_{\mathrm{saved}} = 0$.\footnote{This is an upper-side simplification, because power saved when bypassed network chips sit idle remains unmeasured.}
We represent host power response with a stylized effective power per busy core $W_{\mathrm{core}}$ (W/core).\footnote{$W_{\mathrm{core}}$ is a tunable fleet-average parameter rising from marginal headroom power in low-load regimes to provisioning-inclusive values under heavy load.}
Gross incremental facility power and the relative facility premium are then
\begin{equation}
\label{eq:power}
\Delta P_{\mathrm{fac}} \;=\; \frac{\Delta C_{\mathrm{add}}\, W_{\mathrm{core}}}{10^6}\,\mathrm{PUE},
\qquad
\delta_{\mathrm{fac}} \;=\; \frac{\Delta P_{\mathrm{fac}}}{P_{\mathrm{fac},0}} \;=\; \frac{\Delta C_{\mathrm{add}}\, W_{\mathrm{core}}}{10^6 \, P_{\mathrm{IT},0}}.
\end{equation}
\textbf{In plain terms: extra cores times watts per core times cooling overhead gives the added power, and dividing by the old total gives the percentage increase.}
Under the proportional cooling-overhead assumption, $\mathrm{PUE}$ scales absolute megawatts linearly while canceling exactly from $\delta_{\mathrm{fac}}$.

As a top-down check, if baseline cryptography accounts for fraction $s_{\mathrm{crypto}}$ of facility electricity and its average energy per operation rises by factor $M \ge 1$, then
\begin{equation}
\label{eq:topdown}
\frac{\Delta E}{E_0} \;=\; s_{\mathrm{crypto}}\,(M - 1).
\end{equation}
\textbf{In plain terms: if encryption is a small slice of the electricity bill and it becomes $M$ times as costly, the whole bill grows by that slice times the increase in cost.}
Even at $s_{\mathrm{crypto}} = 0.5\%$, a $20\times$ efficiency loss implies a \tdHalfTwenty facility increase.
However, fleet-wide $s_{\mathrm{crypto}}$ remains unmeasured, so \cref{eq:topdown} serves as an analytical sensitivity check rather than a calibrated estimate.
Separately, software fallback can force extra memory copies, saturate server memory bandwidth, or starve high-wattage AI accelerators of data.
Suppose per-host power then rises by fraction $a$ while delivered workload throughput falls by fraction $d \in [0,1)$.
Replicating hosts to preserve constant application output imposes a joint fleet power premium of
\begin{equation}
\label{eq:capacity}
\delta_{\mathrm{fleet}}(a, d) \;=\; \frac{1 + a}{1 - d} - 1.
\end{equation}
\textbf{In plain terms: if each machine gets less work done, more machines are needed to do the same job, and any extra power per machine multiplies on top.}
For $a = 0$ and $d = 10\%$, preserving output requires \capLossTen more capacity; for $a = d = 10\%$, the joint premium is \capJointTenTen, not $20\%$.
To avoid double-counting with core provisioning, \cref{eq:capacity} is \emph{excluded} from the Monte Carlo draws in \cref{sec:scenarios} and treated as a separate boundary for throughput-bottlenecked clusters.

To illustrate the model's order-of-magnitude behavior, we evaluate a stylized conventional cloud facility of \nServers servers averaging \baseServerW~W each.
That gives \baseServerMW~MW of server IT load plus \baseNonServerMW~MW of network and storage load, or \baseItMW~MW of total IT load.
At an illustrative modal $\mathrm{PUE} = \basePUE$ (between LBNL's 1.145 AI-facility average and 1.45 national average \citep{smith2026lbnl}), baseline facility demand is \baseFacMW~MW, or about 114\,GWh/yr.
We test four regimes (\cref{tab:scenario_spec}) using broad triangular input ranges (log-triangular for $T_1$) meant to span plausible variation rather than pin down any single operator's fleet.

Baseline host throughput is set to $T_0 = 25$\,Gbps/core with $L_0 = 1$, derated for real-world packet and operating-system overhead from our \fleetNodes-node lab range of \fleetAesHwGbpsRange\,Gbps/core.
In R2, where $f_{\mathrm{cpu}}=0$, $T_1 \in [15, 25, 45]$\,Gbps/core spans older through modern server generations.
Traffic $B \in [1, 3, 6]$\,Gbps/server (modal aggregate \baseAggTrafficTbps~Tbps) and $\mathrm{PUE} \in [1.15, 1.30, 1.45]$ span light-to-heavy utilization.
R1 is a conditional endpoint-signing scenario with $H \in [20, 100, 300]$\,s$^{-1}$ and $\Delta t_{\mathrm{hs}} \in [0.10, 0.50, 1.20]$\,ms, anchored to our measured signature ranges in \cref{fig:microbenchmark}b.
Hybrid post-quantum key exchange adds only a small incremental cost: about 22\,$\mu$s for the ML-KEM-768 component, or 4\% of the most likely 0.5\,ms signing increment.
The modal column in \cref{tab:scenario_spec} evaluates the model at the single most likely value of every input, linking the point estimates directly to the Monte Carlo distributions.

\begin{table}[t]
\centering
\caption{Illustrative scenario-input ranges (low--mode--high; $T_1$ log-triangular, others triangular) and resulting facility power premiums ($\delta_{\mathrm{fac}}$) for the stylized \baseFacMW~MW cloud facility, using the shared inputs in \cref{sec:model}.}
\label{tab:scenario_spec}
\footnotesize
\begin{tabular}{@{}>{\raggedright\arraybackslash}p{3.1cm}cccccrr@{}}
\toprule
\textbf{Regime} & $f_{\mathrm{off}}$ & $f_{\mathrm{cpu}}$ & $L_1$ & $T_1$ & $W_{\mathrm{core}}$ & \textbf{Modal} & \textbf{MC med.} \\
 & (\%) & (\%) & (passes) & (Gbps/c) & (W) & $\delta_{\mathrm{fac}}$ & $\delta_{\mathrm{fac}}$ \\
\midrule
R1: Handshake \& web certs & 0 & 0 & 1.0 & 25 & 4--6--9 & \scOnePct & \mcOneMed \\
R2: Partial offload loss & 10--25--45 & 0 & 1.0--1.0--1.2 & 15--25--45 & 4.5--6--9 & \scTwoPct & \mcTwoMed \\
R3: Vectorized SW sub. & 25--45--65 & 15--30--35 & 1.0--1.1--1.5 & 8--14--24 & 5--7--10 & \scThreePct & \mcThreeMed \\
R4: Unaccel.\ SW stress & 40--60--70 & 20--30--30 & 1.0--1.5--2.0 & 1.0--1.8--3.0 & 6--9--13 & \scFourPct & \mcFourMed \\
\bottomrule
\end{tabular}
\end{table}

\section{Scenario Results and U.S. Scaling}
\label{sec:scenarios}

\begin{figure}[t]
  \centering
  \includegraphics[width=0.92\linewidth,
    alt={Two-panel chart showing Monte Carlo scenario-input percentiles across four cryptographic transition regimes and conditional U.S. annual-average GW scaling across LBNL baselines.}]{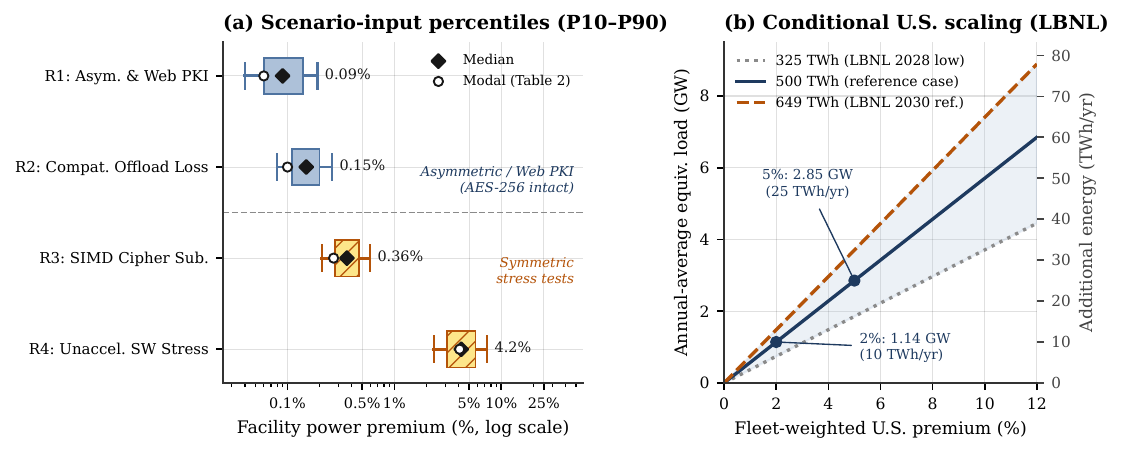}
  \caption{Reproducible scenario-input percentiles and conditional U.S. scaling (\mcDraws draws per regime; \cref{eq:capacity} excluded). \textbf{(a)} Facility power premium (\%, log scale) showing P10--P90 whiskers, interquartile boxes, medians (diamonds), and deterministic modal points from \cref{tab:scenario_spec} (open circles). \textbf{(b)} Conditional annual-average equivalent U.S. load (GW, left axis) and energy (TWh/yr, right axis) versus fleet-weighted national premium across LBNL 2028--2030 baselines \citep{shehabi2024lbnl,smith2026lbnl}.}
  \label{fig:scenarios_grid}
\end{figure}

\Cref{fig:scenarios_grid} (panel~a) displays the resulting percentiles across \mcDraws Monte Carlo draws under the independent scenario-input distributions in \cref{tab:scenario_spec}.\footnote{The RNG seed and replication code are in the online Technical Supplement.}
These ranges are \emph{percentiles under the specified scenario-input distributions}, not empirical confidence intervals across real-world facilities.
They exclude capacity displacement (\cref{eq:capacity}).

Because the key linear inputs ($B$, $H$, $\Delta t_{\mathrm{hs}}$, and $W_{\mathrm{core}}$) are right-skewed, plugging the single most likely value of every input into \cref{eq:cores,eq:power} understates the distribution's center: the modal points in R1--R3 sit below their Monte Carlo medians, near the lower quartile.

Under \textbf{R1} (endpoint-signing migration, $f_{\mathrm{off}} = f_{\mathrm{cpu}} = 0$), all incremental cores come from full-handshake signing: facility power rises by a median of \mcOneMed (10th--90th percentile, P10--P90: \mcOneRange; mode \scOnePct).
\textbf{R2} tests a conditional compatibility disruption in which 10--45\% of traffic falls off network-card or firewall offload silicon onto host CPUs still running hardware AES, even though handshake upgrades do not inherently disable bulk offload.
The median premium rises to \mcTwoMed (P10--P90: \mcTwoRange; mode \scTwoPct).

\textbf{R3} models broad vectorized substitution, subtracting baseline host CPU AES work via \cref{eq:cores} and derating our \fleetNodes-node backup-cipher benchmarks to an illustrative 8--24\,Gbps/core.
The median reaches \mcThreeMed (P10--P90: \mcThreeRange; mode \scThreePct), with roughly 70\% of the added load from bulk traffic, though extreme input combinations in \cref{tab:scenario_spec} can exceed 1\%.
Only \textbf{R4}, an illustrative stress test in which traffic drops to software fallback without dedicated AES instructions, pushes the central distribution into multi-percent territory.
Derating our testbed's \fleetAesSwGbpsRange\,Gbps/core disabled-AES speeds to 1.0--3.0\,Gbps/core across 1.0--2.0 effective passes yields a median premium of \mcFourMed (P10--P90: \mcFourRange; mode \scFourPct), adding roughly two busy cores per server with over 95\% of the load from bulk traffic.
Within these input ranges, the two inputs that matter most in R3 are per-server network traffic, with Spearman rank correlation $\rho = \mcThreeSpearmanTraf$, and replacement software throughput, with $\rho = \mcThreeSpearmanTput$.
Regimes R3 and R4 are conditional stress tests, not forecasts implied by current guidance, which retains hardware-accelerated AES for bulk traffic \citep{nsa2022cnsa20}.

Translating facility-level premiums to U.S. electricity-market scale requires explicit fleet weighting rather than applying a conventional-cloud percentage uniformly across all facilities:
\begin{equation}
\label{eq:national}
\Delta E_{\mathrm{US}} \;=\; \sum_k E_{k,0}\, a_k\, \delta_k \;+\; E_{\mathrm{migration}}.
\end{equation}
Here $E_{k,0}$ is baseline electricity for facility class $k$, $a_k$ is its exposed share during the transition window, and $\delta_k$ is its class-specific premium.
$E_{\mathrm{migration}}$ captures the unquantified one-time cost of re-encrypting stored data if symmetric storage ciphers change.
\textbf{In plain terms: for each kind of data center, multiply its electricity use by its exposed share and its percentage premium, add these up, then add the one-time cost of re-encrypting stored data.}

LBNL estimated 2023 U.S. data center load at 176\,TWh, or 4.4\% of national electricity, and projected 325--580\,TWh by 2028 \citep{shehabi2024lbnl}.
Its 2030 Reference Case is 649\,TWh, or 11.8\% of U.S. electricity, with a 9.5--15.3\% range across scenarios.
In that case, \textbf{AI servers account for 55\% of total electricity} \citep{smith2026lbnl}.\footnote{The remainder spans conventional servers plus shared storage, networking, cooling, and power infrastructure across both AI and non-AI facilities.}
Equipment shares do not map 1:1 to facility-class weights, and AI training clusters carry a smaller direct bulk-encryption share (\cref{tab:archetypes}).
Fleet-level national premiums therefore depend directly on the exposed class weights $a_k$.
Hypothetically, if exposed conventional-cloud facilities represented 45\% of baseline national electricity, a 4.2\% facility premium would correspond to a $\sim$1.9\% fleet-weighted national premium absent throughput stalls (\cref{eq:capacity}).

\Cref{tab:us_grid} therefore presents conditional scaling for \emph{fleet-weighted} national premiums at a 500\,TWh/yr intermediate baseline between LBNL's 2028 and 2030 ranges.
\Cref{tab:archetypes} summarizes qualitative exposure by facility type separately, so readers do not conflate rows across the two tables.
At \$70/MWh, each 1\% fleet-weighted national premium equals \usOnePctTWh~TWh/yr, or \usOnePctGW~GW of \emph{annual-average equivalent load}, and costs \$\usOnePctCostM~M/yr.
A 5\% fleet-weighted premium equals \usFivePctTWh~TWh/yr, or \usFivePctGW~GW of annual-average load and \$\usFivePctCostB~B/yr; at 649\,TWh it would be \usLbnlThirtyFivePctGW~GW.
Annual-average equivalent GW spreads the energy evenly across the year.
It is a useful energy-scale benchmark, not an independent estimate of the peak demand the grid must serve or the generating capacity that must be built.

\begin{table}[t]
\centering
\caption{Conditional U.S. scaling at a 500\,TWh/yr reference baseline (\$70/MWh wholesale; 1\,GW avg.\ = 8.76\,TWh/yr).}
\label{tab:us_grid}
\footnotesize
\begin{tabular}{@{}rrrr@{}}
\toprule
\textbf{National premium (\%)} & \textbf{Energy (TWh/yr)} & \textbf{Avg.\ load (GW)} & \textbf{Cost (\$B/yr)} \\
\midrule
0.5 & \usHalfPctTWh & \usHalfPctGW & 0.18 \\
1.0 & \usOnePctTWh & \usOnePctGW & 0.35 \\
2.0 & \usTwoPctTWh & \usTwoPctGW & 0.70 \\
5.0 & \usFivePctTWh & \usFivePctGW & \usFivePctCostB \\
10.0 & \usTenPctTWh & \usTenPctGW & 3.50 \\
\bottomrule
\end{tabular}
\end{table}

\begin{table}[t]
\centering
\caption{Qualitative exposure by facility type (separate from the fleet-weighted averages in \cref{tab:us_grid}).}
\label{tab:archetypes}
\footnotesize
\begin{tabular}{@{}>{\raggedright\arraybackslash}p{3.3cm}>{\raggedright\arraybackslash}p{2.9cm}>{\raggedright\arraybackslash}p{7.4cm}@{}}
\toprule
\textbf{Facility type} & \textbf{Relative exposure} & \textbf{Main channel} \\
\midrule
AI training clusters & Low direct / stall risk & Small bulk-crypto share; exposed if host stalls idle GPUs (\cref{eq:capacity}) \\
AI inference \& APIs & Moderate & High handshake rates; signing overhead and edge offload limits \\
General cloud compute & Moderate--high & Network-card offload loss plus separate network and storage updates \\
Object storage & High (if cipher changes) & Host encryption plus one-time re-encryption of stored data \\
Content delivery, VPN \& firewalls & Severe & Crypto-heavy appliances with fixed-function offload cliffs \\
\bottomrule
\end{tabular}
\end{table}

\section{Validation and Limitations}
\label{sec:validation}

Two empirical gaps separate these conditional bounds from calibrated national forecasts: fleet-wide telemetry isolating the cryptographic power share ($s_{\mathrm{crypto}}$ in \cref{eq:topdown}), and wall-socket power measurements across hardware offload cliffs.
Raw single-core speed does not map linearly onto full-system wall power, because idle server draw, processor boost limits, memory power, and bypassed network-card savings all alter net watts per gigabyte.
Closing this gap requires controlled AC/DC metered tests across five boundaries: toggling CPU AES instructions against vectorized and software fallback on production x86 and ARM servers; comparing inline SmartNIC/DPU offload against host software at matched link throughput; switching an IPsec tunnel on a fixed-function firewall from offloaded AES to a non-offloaded cipher; measuring TLS and post-quantum stacks under realistic session reuse; and comparing self-encrypting drives against host software disk encryption.
A discontinuous jump in joules per gigabyte caused solely by changing the negotiated cipher on a firewall or DPU would establish the compatibility cliff empirically, independent of future cryptanalysis.
The right metric depends on the workload: \emph{joules per gigabyte} for bulk network traffic and encrypted storage I/O, \emph{joules per authenticated handshake} for handshake upgrades, and \emph{joules per unit of delivered work}, such as an inference token or training step, on AI clusters to capture idle GPU power during host stalls (\cref{eq:capacity}).
Unfortunately, as we do not currently have access to a spare data center to dedicate to these tests, we leave full-scale wall-power validation to operators and other researchers.

\paragraph{Limitations.}
\label{sec:limitations}
Several modeling bounds apply.
The formulation is a static operating-state analysis under frozen hardware that omits refresh schedules, transition duration, latency degradation, and relaxed internal encryption.
Our \fleetNodes-node x86 and \webNodes-device ARM runs measure single-core speed on laboratory hardware rather than wall-metered production servers, while baseline facility size, $W_{\mathrm{core}}$, and throughput derating remain stylized scenario inputs rather than site telemetry.
Monte Carlo draws sample inputs independently with $\Delta P_{\mathrm{saved}} = 0$, so positive traffic--handshake correlation would widen the upper tails, and our intervals reflect chosen distributions rather than empirical fleet uncertainty.

Two domain exclusions also lean conservative.
R1 covers standardized classical and post-quantum handshake upgrades, so layering slower backup post-quantum algorithms could raise handshake costs above R1.
More importantly, storage is only partly covered: encryption at rest enters only as extra passes on network traffic, omitting local storage I/O that never crosses the network and the one-time re-encryption of stored data.
If a storage cipher changed, our premiums would therefore likely understate the power impact, especially for storage-heavy facilities.

\section{Conclusion}
\label{sec:implications}

Three practical takeaways follow for operators, grid planners, and hardware designers.

First, \textbf{the December~2026 NSA, Chrome, and Let's Encrypt post-quantum and web-certificate deadlines will not strain the grid; they are an engineering sprint, not an energy shock.}
Chrome's March~15, 2027 cutoff targets certificate-authority keys signed once at issuance \citep{chrome2026p256}, and recommended server upgrades \citep{letsencrypt2026crypto} run only once per full handshake even though signing takes \fleetPthreeEightFourRange to \fleetRsaThreeKRange longer on x86 (\webPthreeEightFourRange to \webRsaThreeKRange on ARM).
With bulk AES intact \citep{nsa2022cnsa20}, our illustrative scenarios add a median of only \mcOneMed (R1; P10--P90: \mcOneRange) or \mcTwoMed under offload disruption (R2; \mcTwoRange), equating to roughly 0.05--0.09\,GW and \$30--\$55\,M/yr at 500\,TWh/yr.
Operators face a software and certificate-rotation race, while grid planners do not need to revise near-term load forecasts.

Second, \textbf{gigawatt-scale grid impacts happen only if data centers lose AES without a fast software fallback, or if bottlenecks stall whole clusters.}
Switching to a vectorized backup cipher like ChaCha20 keeps power increases below 1\% across most conventional-cloud scenarios once existing CPU encryption is netted out (R3: median \mcThreeMed, P10--P90 \mcThreeRange; only extreme inputs exceed 1\%).
Multi-percent jumps require unaccelerated fallback (R4: median \mcFourMed, P10--P90 \mcFourRange) or whole-cluster capacity displacement (\cref{eq:capacity}).
In that bulk-encryption tail, a 1--5\% fleet-weighted U.S. shock demands 0.6--2.9\,GW and \$350\,M--\$1.75\,B/yr.

Third, \textbf{the stranding risk sits in fixed-function network and storage chips, not host CPUs, so buy and build programmable crypto hardware now.}
Newer CPUs lose a larger relative speedup if AES circuits are bypassed (\fleetAesSwRange in our testbed), yet still retain fast vector fallback.
Fixed-function firewalls, SmartNICs, and terabit switches hardwire AES with no software upgrade path.
Prioritizing programmable cryptographic acceleration is therefore both an energy hedge and a security safeguard against retirement deadlines measured in months.\footnote{Examples include flexible network processors, reconfigurable chips such as FPGAs, and broader CPU vector instructions.}

Looking ahead, power planners, utilities, and compute operators should not wait for a bulk-encryption crisis to begin coordinating.
As AI-assisted cryptanalysis and quantum readiness make cryptographic retirements faster and less predictable, energy and infrastructure teams need shared channels to monitor algorithm risk and fold cryptographic agility into multi-year hardware procurement and capacity timelines.
Treating cryptographic volatility as a joint compute-and-energy planning problem today is far cheaper than scrambling to provision gigawatts and replace stranded silicon on a 100-day clock.


\PrintBibliography

\end{document}